# Achieving picometric accuracy with the S-Dirac reconstruction method

Cyril Guedj*
*Univ. Grenoble Alpes, CEA, Leti, F-38000 Grenoble, France.
cyril.guedj@cea.fr ; https://orcid.org/0009-0004-9506-9875

***Abstract* :**

The best accuracy is required to analyze the structure of critical interfaces, hence advanced computational methods are required to analyze high-resolution TEM images. To denoise and super-resolve the positions of atoms from a noisy datacube, the sparse-Dirac method involves extracting the Dirac delta functions at the positions corresponding to the most probable locations of the atomic potentials, while effectively removing noise and distortions. Fully relativistic image simulations for gold demonstrate that the “ideal” TEM image mainly consists of sparse atomic quasi Diracs, which agrees with the S-Dirac modeling approach. Advantageously, the atomic decomposition of datacubes using the S-Dirac method strongly improves the distribution of metrological accuracies, even for extreme levels of noise, in the case of a theoretical fractal distribution of atoms or for an experimental dislocation core in silicon. A picoscopic accuracy is obtained if the noise level is below a computable threshold.

## 1. INTRODUCTION

Denoising and super-resolution (SR) are key tools to strongly improve data analysis[1]. Various SR approaches have been developed to increase the spatial resolution, defined [2,3] in the real space by the smallest object that can be separately identified. In 2021, ptychography enabled transmission electron microscopy (TEM) to reach [4] a spatial resolution of 20 pm. Electrons with energies above 20 keV have a deBroglie wavelength below 10 pm, therefore according to the Rayleigh criterion they can provide subatomic information about the structure of materials, interfaces and defects such as dislocations or grain boundaries. To reach the ultimate spatial resolutions required by the most advanced nanoscopies, a careful optimization of the instrumental parameters is necessary. In the field of TEM, the Holy Grail quest for better resolution has been mostly focused on instrumental optimization with the implementation of impressive image and probe aberration correctors [5]. Other very interesting approaches include quantum electron microscopy (QEM) or ptychography [6] with the possibility to achieve sub-0.5-angstrom–resolution, even in an uncorrected electron microscope using advanced numerical techniques [7].

And there is still some space for algorithmic optimization of the data analysis, for instance to denoise and improve the accuracy of the atomistic interpretation. For electron microscopy images, the specific topology of all possible images is governed by the physics of the electron-atom interactions collected by a dedicated instrumentation. The cross-sectional TEM sample is a sparse distribution of atoms in matter. Hence a denoising and super-resolution strategy highly specific to HRTEM and HRSTEM datacubes is presented here. This universal method has been tested and validated with hundreds of synthetic and real test cases, for instance to model the structures and their evolutions at the atomic scale during the transformation of SnS into $SnS_2$ [8] or to map interstitial atoms [9]. The numerical sparse-Dirac method belongs to the broad field of sparse modeling [10], [11], [12], [13], [14], [15]. The corresponding mathematical theory of super-resolution has been rigorously established in several milestone papers [16], [17], [18], [19]. Here an original Sparse-Dirac (= S-Dirac) algorithm is specifically tuned to microscopy data at atomic resolution to converge efficiently towards the stable ground truth. The basic idea consists in denoising the data and removing the experimental distortions to find the highest probability to find the atoms responsible for the measured contrasts. Mathematically, the algorithm performs an off-the grid variational sparse spike recovery, hence a reconstruction of Diracs from the datacube using super-resolved sparse modeling. This conversion of a datacube into its corresponding atomic positions is hereafter referred to as an atomic decomposition.

In summary this paper provides a novel method, to denoise and superresolve the experimental high resolution TEM or STEM datacubes, which is rigorously validated by a quantitative approach to estimate the accuracy of the atomic decomposition versus the amount of noise. For convenient benchmarking, empirical models and original data are also provided. The modeling of image and noise will be followed by the description of the algorithm, before presenting the results focused on accuracy and applied to reference benchmarking cases.

## 2. MATERIAL & METHODS

### 2.1) Simulation of ground truth TEM images

The high resolution TEM or STEM images may be obtained by simulation using a variety of programs, such as abTEM [20], Prismatic [21], [22] MULTEM [23], [24], Dr. Probe [25], QSTEM [26], xHREM / WinHREM [27], JEMS / EMS [ 28], [29], STEM_CELL [30], [31], STEMSIM [32], [33], computem / TEMSIM [34], μSTEM [35], SimulaTEM [36]; CTEMsoft [37], MEGACELL [38], FDES [39]. From these simulation tools, a reference image is computed. The advantage of a numerical simulation is that the ground truth is known mathematically, hence the accuracy can be estimated in a simple and reliable manner, without any doubt induced by the various possible sources of experimental errors.

In a real experimental image, many possible sources of noise and distortions may occur [40]: beam-induced damage, charging, amorphization, sample drift, electronic drift, scan distortions, environmental vibrations, phonon noise (mostly thermal), optical aberrations, chanelling effects, mobile defects, surface relaxation, mechanical stresses, surface roughness and contamination, spread of focus, energy spread, Coulomb delocalization effects, electrical instabilities, electromagnetic noises, residual calibration errors, detector imperfections, non-linearities, Poisson and shot noise, readout noise, (in)elastic single or plural scattering effects, errors in repetability and reproductibility, Heisenberg uncertainties, human errors, etc.

The image noise has a variety of possible origins, [41] such as TEM detector noise, impact of TEM camera modulation transfter function, photon shot noise, fixed pattern noise, dark-current noise, dark-current nonuniformity, dark-current shot noise, readout noise, thermal noise, flicker noise, reset noise, black pixel noise, Zinger noise, upper-clip noise, quantization noise, etc.. For STEM, additional contributions are usually added such as scanning jitter distortions, STEM detector noise, fast scan noise, row-line noise and post-processing distortions, etc.

In addition to these sources of noise and distortions, the data analysis itself could add some deviation from trueness, such as the numerical uncertainties, the simulation approximations, the imprecisions in peak localization algorithms, the model approximations, the uncertainties in the reference itself and various numerical difficulties such as the non-differentiability at the voxel boundaries for instance.

After studying many models of noises (gaussian, poissonian, etc.), here the chosen noise is actually measured by HRTEM during a real experiment in vacuum, close to the sample under observation, after precise instrumental tuning. This experimental noise called “HRTEM noise” (Figure 1) is probably one of the most realistic models of noise since it is measured *in-situ*, and not simulated. This additive noise is added to the ground truth datacube to estimate the subsequent deviations from ideality before and after S-Dirac reconstruction. The additive noise level was varied over a range of $2^n$ with $-1<n<11$ to encompass a very broad range of experimental conditions.

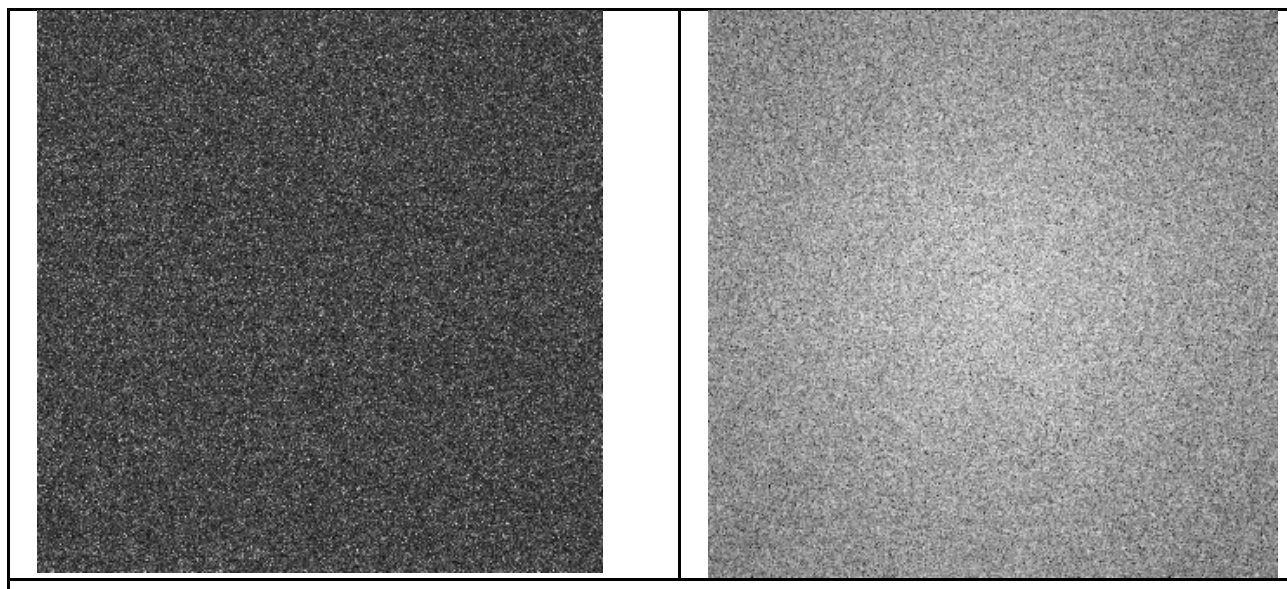

**Figure 1.** Experimental HRTEM noise in real space (left) and reciprocal space (right).

Figure 1 shows this noise in real and reciprocal spaces. The corresponding intensity histograms are depicted in Fig. 2. These distributions are consistent with an asymmetric generalized normal distribution model according to the following equations :

$$
\begin{aligned}
y &= a \exp[-|b(x-c)|^d] \quad if\ x \leq c \\
y &= a \exp[-|e(x-c)|^f] \quad if\ x \geq c
\end{aligned}
\tag{1}
$$

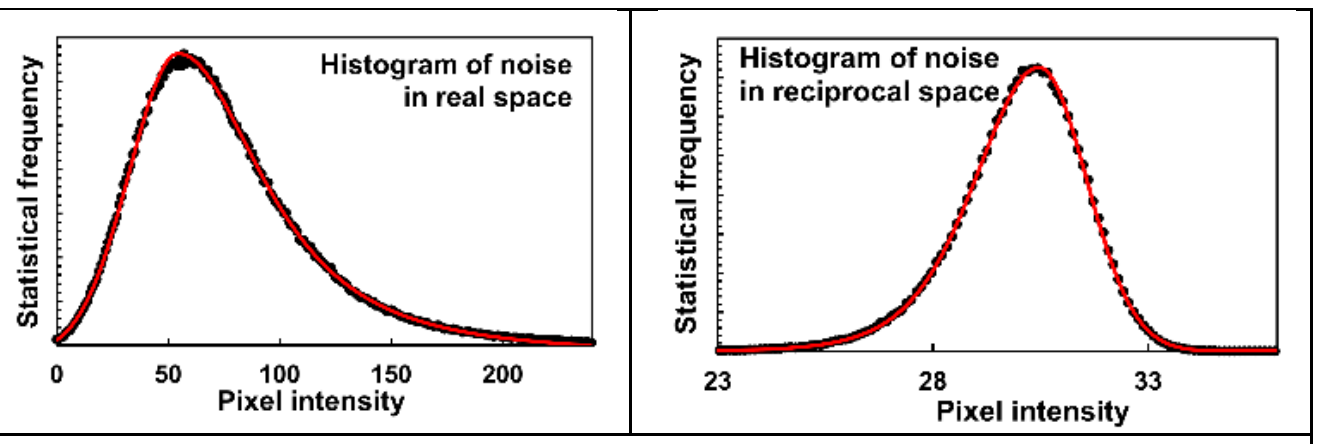

**Figure 2.** Experimental HRTEM noise histograms in real space (left) and reciprocal space (right).

For benchmarking purposes, the distributions in real (resp. reciprocal) space are experimentally fitted with a= 33984.15, b= 0.000185, c= 9320.16, d= 3.29, e= 0.000182; f= 1.13 (resp. with a= 45593.17, b= 0.43, c= 30.57, d= 1.86, e= 0.71; f= 1.70).

### 2.2) Quantification of noise

To quantify the amount of noise, the classical indicators are used: SNR (signal to noise ratio), PSNR (peak signal to noise ratio), RMSE (root mean square error), MAE (mean absolute error). To avoid any ambiguity, the formulaes are summarized below [42] , [43] :

$$\mathrm{SNR} = 10 \log_{10} \left( \frac{\sum_{x=0}^{n_x-1} \sum_{y=0}^{n_y-1} [r(x,y)]^2}{\sum_{x=0}^{n_x-1} \sum_{y=0}^{n_y-1} [r(x,y) - t(x,y)]^2} \right) \tag{2}$$

$$PSNR = 10 \, Log \left[ \frac{\max(r(x,y))^2}{\frac{1}{n_x n_y} \sum_{x=0}^{n_x-1} \sum_{y=0}^{n_y-1} [r(x,y) - t(x,y)]^2} \right] \tag{3}$$

$$RMSE = \sqrt{\frac{1}{n_x n_y} \sum_{x=0}^{n_x-1} \sum_{y=0}^{n_y-1} [r(x,y) - t(x,y)]^2} \tag{4}$$

$$MAE = \frac{1}{n_x n_y} \sum_{x=0}^{n_x-1} \sum_{y=0}^{n_y-1} [r(x,y) - t(x,y)] \tag{5}$$

In practice the measures are obtained with the program Fiji [44]. Consequently, all results presented here are readily verifiable. The “SNR” plugin [43] compares a reference image r(x,y) with a test t(x,y). After noising the ground truth image r(x,y), the input PSNR is used to quantify the image degradation, by comparison with the noised image t(x,y). After S-Dirac reconstruction, the output PSNR provides a reference benchmarking metrics to estimate the efficiency of the reconstruction by comparison with the noise-free reference.

### 2.3) Quantification of accuracy

The noise strongly impacts the accuracy of the atomic decomposition. According to the official definition [45], the measurement accuracy quantifies the closeness of agreement between a measured quantity value and a true quantity value of a measurand. Hence, the accuracy is a precise metrological term suited to quantify the deviation from the true positions in real space. So here the reconstruction accuracy is estimated by measuring the Euclidian distance between the noise-free reference atomic positions and the corresponding positions estimated after adding noise to the datacube. This positional measurement error provides a direct numerical measure of the discrepancy between the noisy and the reference atomic positions and is therefore used here as an operational measure of accuracy of the S-Dirac reconstruction method. In practice, to precisely estimate the atomic positions from the images, the dedicated program Trackmate [46] is operated, using the differences of Gaussian (DoG) detector computed in real space. It is probably the quickest to detect small spot sizes ( ~ 5 pixels). Spots found too close are suppressed, hence this approach is consistent with the sparse modeling approach, which inherently avoids overestimating the number of peaks by definition. This detector can do sub-pixel localization of spots using a quadratic fitting scheme. The LAP tracker [46] provides an universal method to estimate the measured atomic displacement due to noising. The implementation of this tracker is based on the Linear Assignment Problem mathematical framework [47]. Here, splitting and merging events are obviously excluded because the number of atoms is unchanged after noising. Linking costs are proportional to the square distance between source positions (noise-free) and target spots (impacted by noising), which makes this tracker suitable for Brownian motion. Solving the LAP relies on the Jonker-Volgenant solver and a sparse cost matrix formulation, which is convenient to handle very large problems. [46] To perform the atomic decomposition, the sparse Dirac reconstruction method is explained below.

# 3. THE S-DIRAC METHOD

## *3.1. Theory of sparse atomic reconstruction*

### 3.1.1) Mathematical background

The numerical sparse Dirac methodology belongs to the broad field of sparse modeling, and is specifically tuned to microscopy data at atomic resolution in real and reciprocal spaces. The reconstruction aims at converging towards ideality in real space, in reciprocal space, in the probability space of the real space, and in the probability space of the reciprocal space (Figures 1&2). Time is another dimension included in this specific data analysis, since the noise is usually fluctuating much more than the atoms in stabilized conditions of observation. In general, the atoms are mostly impacted by thermal motion which is basically an oscillation around a median center of mass, whereas the noise is fluctuating much more. Hence, the highly fluctuating signal is treated as noise and removed.

The correctness of atomistic interpretations of TEM data relies exclusively on the numerical inversion of the TEM imaging process. A high-resolution image may exhibit an intensity distribution looking like the atomic arrangement of the crystal, but the real positions of the atoms can only be decided on the basis of quantitative image simulations, since the atomic positions are not always matching the local extrema of the measured contrasts. The goal of the S-Dirac reconstruction method consists in recovering sparse Diracs (spikes or point wise projection of atomic potentials along the viewing direction) from low resolution noisy and distorted data. This idea originates from astronomy [48] and sparse modeling for image and vision processing [49], because a high resolution TEM image can always be decomposed into a patchwork of distorted Diracs due to the natural sparsity of matter at the atomic level. From a mathematical perspective, in the space of positive Radon measures, the datacube y is therefore modeled by a linear combination of $\delta$ Diracs $m = \sum_{j=1}^{N} a_j \delta_{x_j}$, (6) with amplitude $a_j \in \mathbb{R}^+$ and positions $x_j \in x$, where $x \subseteq \mathbb{R}^d$ is the Hilbert space associated to the TEM sample. The Diracs are modified by the TEM instrumental setup through a distortion operator $\Phi$ accounting for the contrast transfer function, aberrations, downsampling, instrumental setup, sample thickness, etc. such as $y \stackrel{\text{def}}{=} \Phi m + \text{noise}$. (7) The S-Dirac SR algorithm is solving this basic equation by reconstructing the set of Diracs m from the experimental datacube y through highly efficient and robust noise and distortion elimination. The atomic decomposition of the datacube transforms the experimental datacube into the corresponding atomic positions represented by Diracs in real space. The process is illustrated in Figure 3 in the most simple case of a monolayer sample, where heavy atoms are generally situated at the image extrema. The discrete pixel (green) is algorithmically reconstructed into a Dirac (red) with sub-pixel precision to model the precise atomic position corresponding to the pixelated contrast.

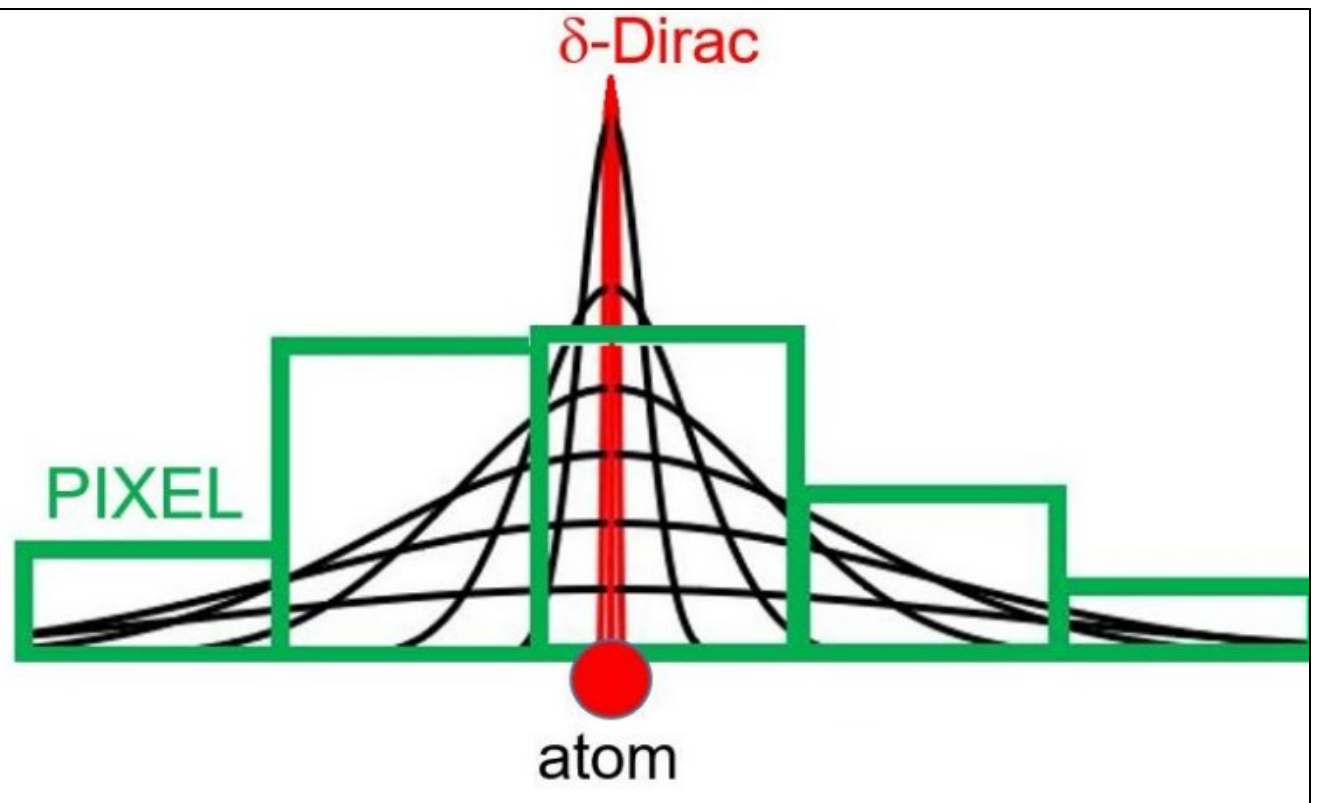

**Figure 3.** 2D illustration of the S-Dirac atomic decomposition method in the simplest case of monolayer samples, where the projected atomic potential is directly related to the extremum of the image contrast, hence no distortion correction is needed ($\Phi=1$). Pixels (in green) are much bigger than the sharp δ-Dirac (in red) obtained by S-Dirac reconstruction. The atomic position is obtained with sub-pixel accuracy, hence super-resolution is achieved.

The verifications of the validity of the S-Dirac atomic decomposition process consist in downscaling the initial noise–free ground truth image, applying a distortion operator, adding some noise, and verifying that the S-Dirac treatment properly removes nearly all the noise and reconstructs all the atomic contributions from the original test image, restoring them to positions closely matching their true locations. The method is designed for HRTEM, HRSTEM, BF, DF, ADF, ABF, HAADF, 4D-STEM, ptychography, and the energy-filtered variants. The algorithm is intended to be universal and an adaptative program has been realized.

By design, the ground truth image (consisting of Diracs on a dark background) remains invariant after S-Dirac reconstruction, while a noisy datacube converges towards the corresponding ground truth datacube. The algorithm is fully deterministic hence no hallucination is possible and no training is necessary. This universal method is fast, and has been tested and validated during several years with hundreds of synthetic and real test cases, for instance to model the structures and their evolutions at the atomic scale during the transformation of SnS into $SnS_2$ [50], or to map interstitial atoms [51].

Historically, the methodology has been also tested and validated for all the available defects of graphene, in comparison with detailed molecular dynamics simulations [52]. At that time, it was necessary to push the spatial resolution and precision to their ultimate limits to compare the theoretical simulations with the corresponding experimental data. However, the algorithmic details and the resulting accuracy have yet to be reported.

### 3.1.2) Physical background

In the real world, the spikes produced by physical atoms are fully consistent with the sparse Dirac mathematical model, because the partially-repulsive interatomic potentials between atoms inherently produces sparse projected atomic potentials, for all materials. Physical sparsity arises naturally from the inherent nature of interatomic potentials in all materials. Inside the sample, the interatomic area mostly consists of complex charges distributions obtained for instance by ab-initio time-dependent density functional calculations [53]. In terms of physical atomic orbitals, the atomic signal is described by its dominant centrosymmetric contributions averaged during the time interval of a typical experiment, because these strongly localized regions have the highest scattering probability and the best energetic stability. Chemically, the atomic signal embodies the unique fingerprint of the most significant interactions between the probing electrons and the atomic orbitals that govern contrast formation in high resolution TEM imaging. Hence the S-Dirac method provides an atomic decomposition of the image, simultaneously grounded in physicochemical principles and rigorous mathematical formalism.

To obtain the best possible simulated image at 0 K, the fully relativistic treatment of elastic electron-matter scattering is obtained by solving the Dirac equation with the multislice algorithm [54]. If the spin polarization is neglected, in the approximation for weak scattering potentials, a Schrödinger-type equation is obtained with relativistically-corrected mass and wavelength. Solving the Dirac or Klein-Gordon equation for various cases lead to the description of the contrast close to the atom by smooth functions usually belonging to the Schwartz space [55], i.e. belonging to $C^{\infty}(\mathbf{R}^n)$ with rapidly decreasing derivatives, in the field of infinite-dimensional distribution theory. Dirac equation combines quantum mechanics and relativity with an extreme level of precision, predicts the existence of positrons and generated the quantum field theory. In the general case, the exit-plane wave function in the exit plane of the specimen surface is determined by the quantum field physical interaction inside the specimen.

The result of the relativistic image calculation [56] is illustrated in Figure 4 in the case of 10.2 nm thick pure gold (Fm3m; a=407.694 pm) oriented [100]. The image classically consists of bright spots (~Diracs) located at the positions of the Au atomic columns surrounded by highly complex information, resulting of complex wave constructive and destructive interferences. The spikes produced by Au atoms are fully consistent with quasi-Diracs. The partially-repulsive interatomic potentials between atoms inherently produces sparse Dirac combs, for all crystals. Unavoidably, some artifacts occur at the discontinuity between neighboring pixels in the experimental image, because of the non-differentiability at the pixel boundaries. Hence the simulated discrete images will always contain imperfections [56].

The Figure 5 shows the radially-averaged contribution around the atom (at r=0), clearly distinct from the surrounding interatomic signal.

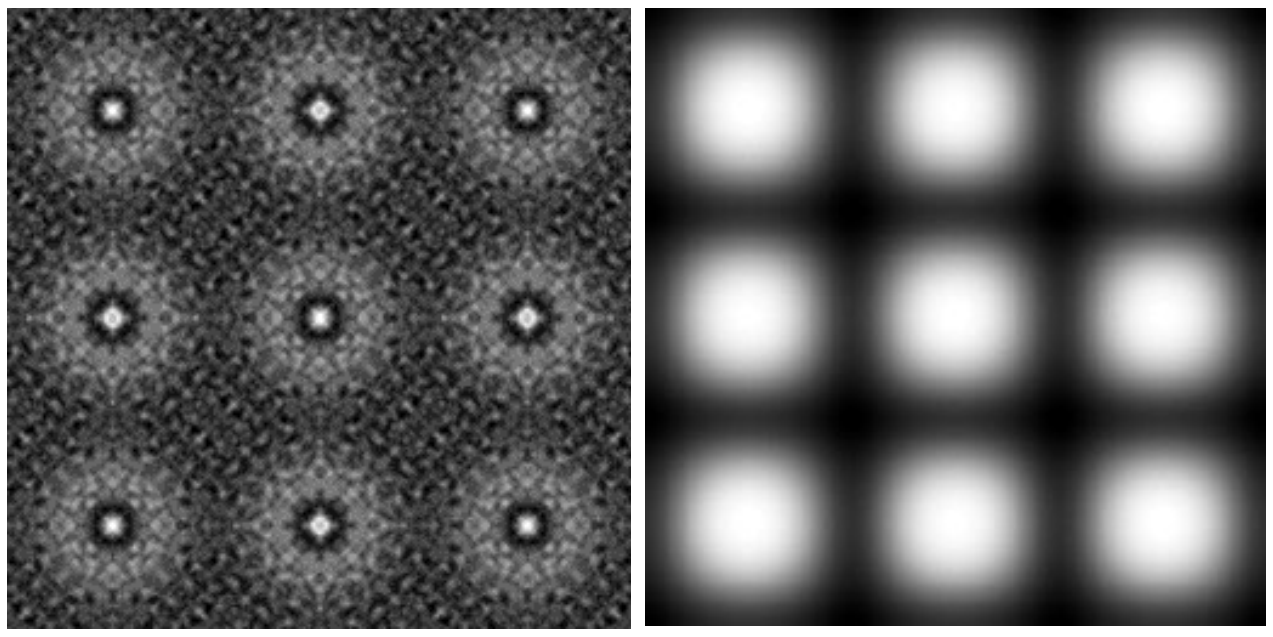

**Figure 4. Real-space images of gold (size 611 x 611) $pm^2$.** ***Left:*** computed HRSTEM image (modulus of object exit wave) of pure gold (Fm3m; a=407.694 pm), oriented [100] using fully relativistic simulation [56] with a sample thickness of 10.2 nm. This is considered as the ground truth image for gold. Right: HAADF calculation at 0 K and Scherzer defocus (-1.94 nm) using QSTEM software [26] with a resolution of 10 pm and all aberration coefficients equal to zero except the spherical aberration = 0.001 mm. The illumination angle is 20 mrad and the collection angle [70-200] mrad.

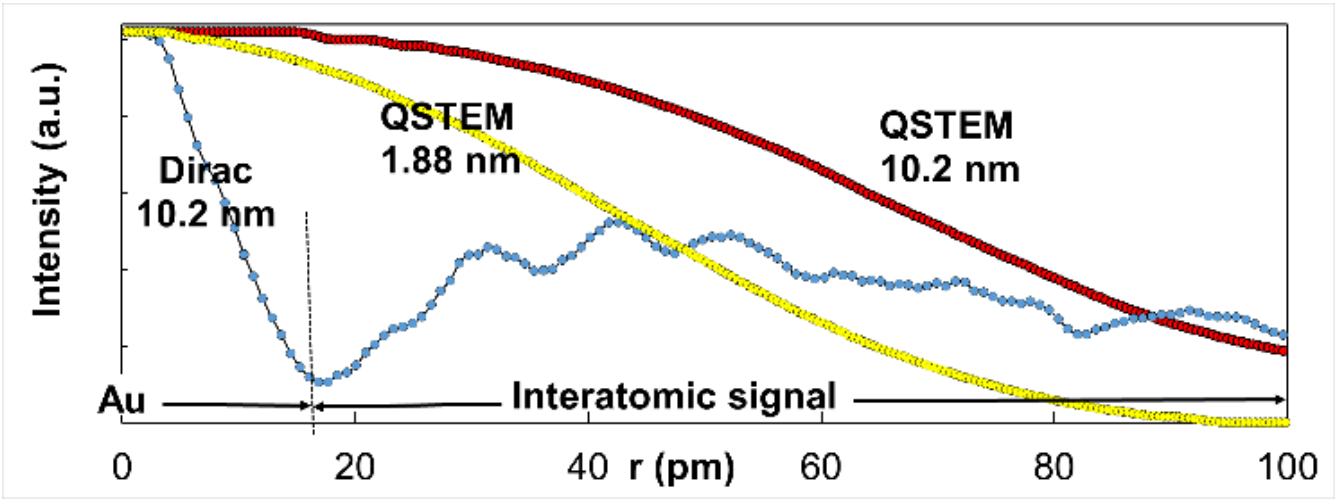

**Figure 5 | Radial intensity profile of an HRSTEM spot** around Au atomic column oriented [100] using fully relativistic simulation (Dirac) with a sample thickness of 10.2 nm, compared to 1.88 nm-thick and 10.2 nm-thick gold calculated with QSTEM [26].

From these image simulations, it appears that a Dirac is a good mathematical model to describe an “idealized” TEM image (without noise and distortion) around an individual atom including relativistic effects. In practice, various sources of additional noises and distortions are usually observed in real images, hence these point-wise sources are systematically distorted in the experimental data via the global distortion operator named $\Phi$ which provides a unified mathematical representation of all physical effects distorting the image.

From a modeling perspective, Dirac impulses on a black background provide the most elementary physical representation of the atom at 0 K projected along the direction of observation in the absence of noise, distortions, and measurement artifacts, in agreement with the S-Dirac atomic reconstruction method. The corresponding algorithm is explained in details below.

## *3.2. The S-Dirac algorithm*

The algorithmic implementation of the S-Dirac reconstruction method is summarized below and in Figure 6. It can be viewed as a special case of a more general sparse representation framework for inverse problems in image processing, where the dictionary consists in distorted Diracs on a dark background. Related ideas have been suggested in image compression, denoising [57], and restoration [58], but our original algorithm is strictly focused on TEM only. The most classical steps, well documented in the litterature, are obviously not detailed here for the sake of simplicity. The algorithms works also *mutatis mutandis* by replacing an image by a stack of images (= datacube) for instance in tomography.

**The S-Dirac algorithm :**

**1: INPUT:** a low resolution noisy image = y, a 2D convolution kernel = HBSG, the inverse distortion operator = $\Phi^{-1}$, the artifact threshold = a1, the reconstruction threshold = b1, the maximum TEM image intensity = max

**2:** Removal of artefacts by normalizing the histogram:
-Outlier removal (to remove parasitic cosmic rays)
-NaNs removal
-Computing the median MED1
-Computing the standard deviation STD1
-Computing the threshold TRESH1= MED1 + a1 *STD1
-Replacing each pixel intensity I by 0.5(abs(I- TRESH1)+(I-TRESH1)) where abs is the absolute value
-Normalizing the intensity in the [0-max] range

**3:** Removal of other classical artefacts such as drift
**4:** Convolve the image with HBSG
**5: FOR** each super-resolution step,
  -Perform Total Variation regularization to double the number of pixels per spatial axis
  -Convolve the result with HBSG
**6: END**
**7:** Histogram reconstruction:
-Computing the median MED2
-Computing the standard deviation STD2
-Computing the threshold TRESH2= MED2 + b1 *STD2
-Replacing each pixel intensity I by 0.5(|I- TRESH2|+(I-TRESH2))
- Normalizing the intensity in the [0-max] range

**8:**Convolving the resulting image with HBSG to generate y_denoised

**9:** Distortion corrections:
-Applying $\Phi^{-1}$ to y_denoised to generate the Diracs materializing the atomic positions

**10: OUTPUT :** denoised and super-resolved image = y_SR

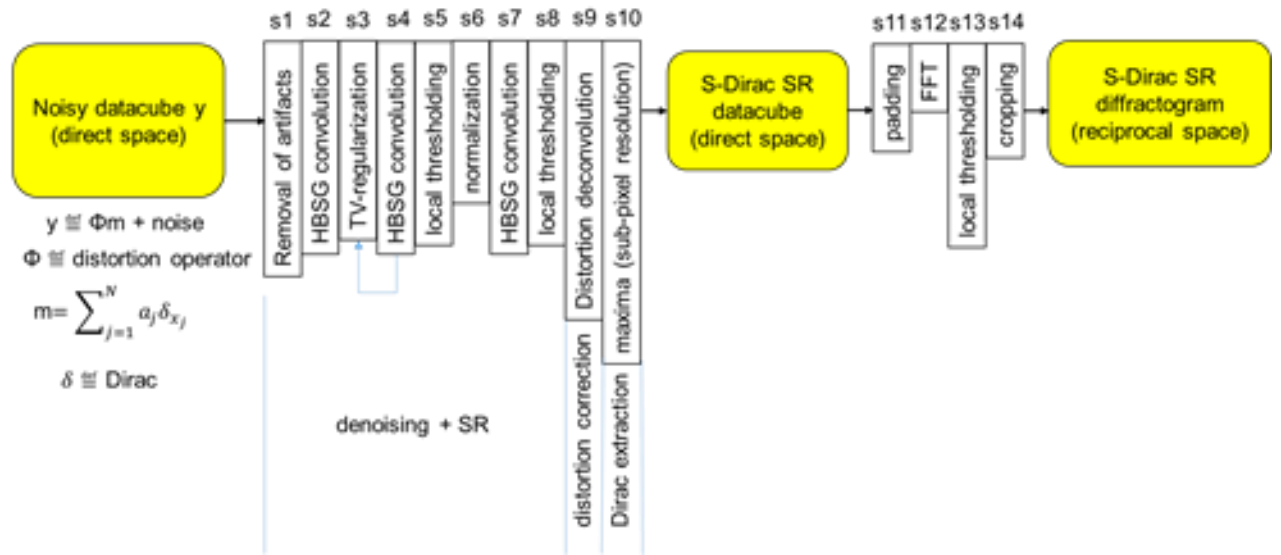

**Figure 6**. Architecture of the S-Dirac reconstruction algorithm. All steps (from s1 to s14) are fully deterministic. The step s1 consists in the removal of experimental artifacts. s2 and s4 are the convolution with the HBSG filter. s3 is a classical Total Variation regularization step that doubles the number of pixel per spatial axis. The local tresholding s5 replaces the noisy background by zero. The normalization step (s6) outlines the smallest features such as interstitial atoms. The distortion correction s9 removes the effect of the distortion operator $\phi$. The $\delta$-Diracs may be extracted from the local maxima of the resulting sparse spikes obtained with subpixel precision at step s10. These sequential steps provide the S-Dirac SR datacube in real space. The SR diffractogram is obtained by subsequently applying padding step s11, before FFT (s12), and local thresholding (s13) to build the dark background around diffraction spots, before optional cropping (s14).

In the case of time acquisitions, the S-Dirac algorithm exploits the temporal coherence of the atomic signals, whereas stochastic temporal fluctuations are treated as noise.

Basically the image is denoised, the number of pixel per axis is doubled by total variation regularization at each iteration (= super-resolution), the distortion is removed and the Diracs are reconstructed at the closest vicinity of the most probable atomic locations. Compared to the taxonomy of the existing state-of-the-art super-resolution techniques [59], an original filtering step is implemented to reconstruct and denoise the image: the Half-Ball Savitsky-Golay [60] (HBSG) filter. A bigger kernel generally increases the sparsity. Each HBSG convolution step contributes to the convergence towards ideality. The step of TV regularization and Bregman iteration (s3) has been already adopted in variational super-resolution methods to promote edge-preserving reconstructions and improve detail recovery [61]. This method is a geometric regularization method that increases the number of pixels while keeping the local expected topology of the signal around each atomic contribution. A number of iterations (the only adjustable parameter) of 100 is always sufficient for proper adaptive reconstruction. Each TV upscaling step doubles the pixel count along each spatial dimension. The subsequent HBSG filtering s4 always removes all upscaling artifacts. Steps S3 and S4 are repeated iteratively, progressively increasing the pixel density at each stage ( = SR). The limit is dictated by the available memory and computational power. The resolution increase is obviously never infinite, because the noise unavoidably degrades the relevant signal. The local thresholdings s5 and s8 replace the noise by zero around the main spikes, to build the black background and converge towards ideality in the probability space of real space. The normalization s6 is designed to enhance the smallest features such as interstitial atoms if needed. A simple analytic function to perform tresholding in 32 bits is $0.5(|I-tresh|+(I-tresh))$, where tresh is the numerical value of the threshold, and I the initial pixel intensity. The threshold may be finely tuned to specific cases. For example, the threshold is lowered to detect interstitial atoms or to obtain atomistic models with a lot of details in real space. The HBSG filter is employed in step (s7) to promote convergence toward the ideally-expected radial symmetry in real space if necessary. The correction of distortions s9 removes the effect of the operator $\Phi$. In the most complex case, a detailed simulation including all instrumental parameters (aberration coefficients, defocus, convergence angle, sample thickness, etc.) is required, but for an ideal aberration-corrected image with a 1 monolayer-thick sample, no distortion correction is required in the best cases. For thick samples, the Diracs may not be directly linked to the atomic positions, and the physical interpretation requires mandatory atomistic simulations to estimate $\Phi$, for instance by using a reference material like gold or silicon during the experiment to finely tune the simulation parameters. All standard methods for atomistic interpretation of TEM images could be used to obtain the operator $\Phi$ and its inverse $\Phi^{-1}$. At stage s10, the maxima obtained with subpixel accuracy can be used to obtained the positions of the Diracs with maximum precision and accuracy, and all the techniques developed by mathematicians for SR may also be used. The extracted Diracs are located at the most probable average atomic potential projected along the measurement direction. The superresolved diffractograms are obtained from the super-resolved datacubes after padding (s11), fast-Fourier transform (s12), local normalization (s13) and optional cropping (s14), to converge towards ideality in reciprocal space. The local normalization s13 is designed to converge towards ideality in the probability space of reciprocal space. The full method [62] is valid for datacubes in hyperspaces and has been tested and validated during several years for various experimental and simulated cases, with a success rate of 100 %, leading to an accuracy depending of the initial amount of noise.

## 4. RESULTS: ACCURACY VERSUS NOISE

### *4.1) Simulated case of a fractal distribution of atoms*

To describe one of the most difficult samples with a broad distribution of bond lengths and angles, a fractal distribution of atoms is chosen. This “worst case” sample aims at demonstrating that the S-Dirac reconstruction method is not restricted to a specific crystallographic structure, but is suited to a broad range of possible configurations. With this specific sample, many other denoising method based on the periodic crystalline order will fail, like for instance Wiener based [63], [64]. Hence this structure is a possible reference to challenge all denoising strategies, for instance those based on artificial intelligence [65].

In practice to generate this fractal distribution of atoms, the program ComsystanJ [66] is used to generate images with a size of 2048*2048 pixels in 8 bits grey, fractal random shapes filled circles (size 3), a fractal dimension of 2, and a scaling factor of 0. An example of resulting image is displayed in Figure 7, with the corresponding FFT. Interestingly, no specific feature is obtained in reciprocal space, hence it is not possible to use the classical Fourier filters such as Wiener or variants to correct the distortions. This structure is therefore ideal to demonstrate the efficiency of any denoising method without using filtering in reciprocal space.

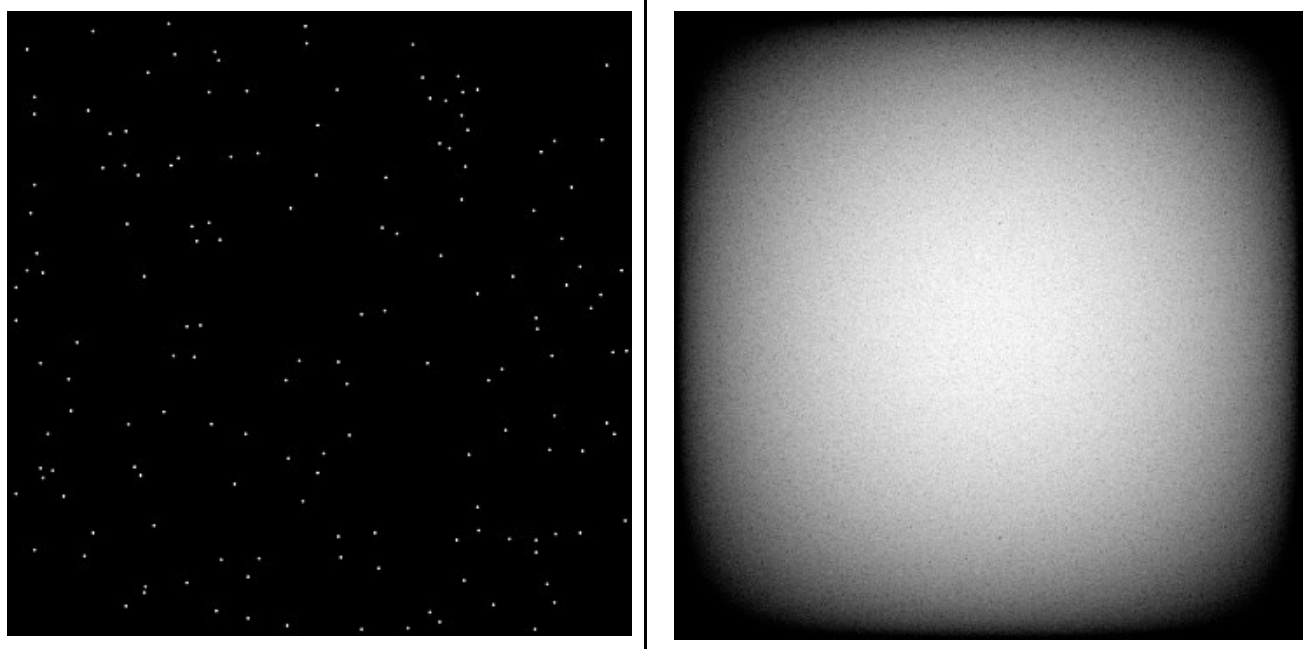

**Figure 7** simulated image of a fractal distribution of atoms on a dark background (left) and corresponding fast-Fourier transform (right). Size: 1024x1024 $pixels^2$, a realistic calibration scale is 1 pm/pixel.

The reconstruction performance of the S-Dirac method is displayed in Figure 8, in the case of an input PSNR of 6.713 dB (left). After S-Dirac reconstruction (right), all atoms are restored close to their initial positions.

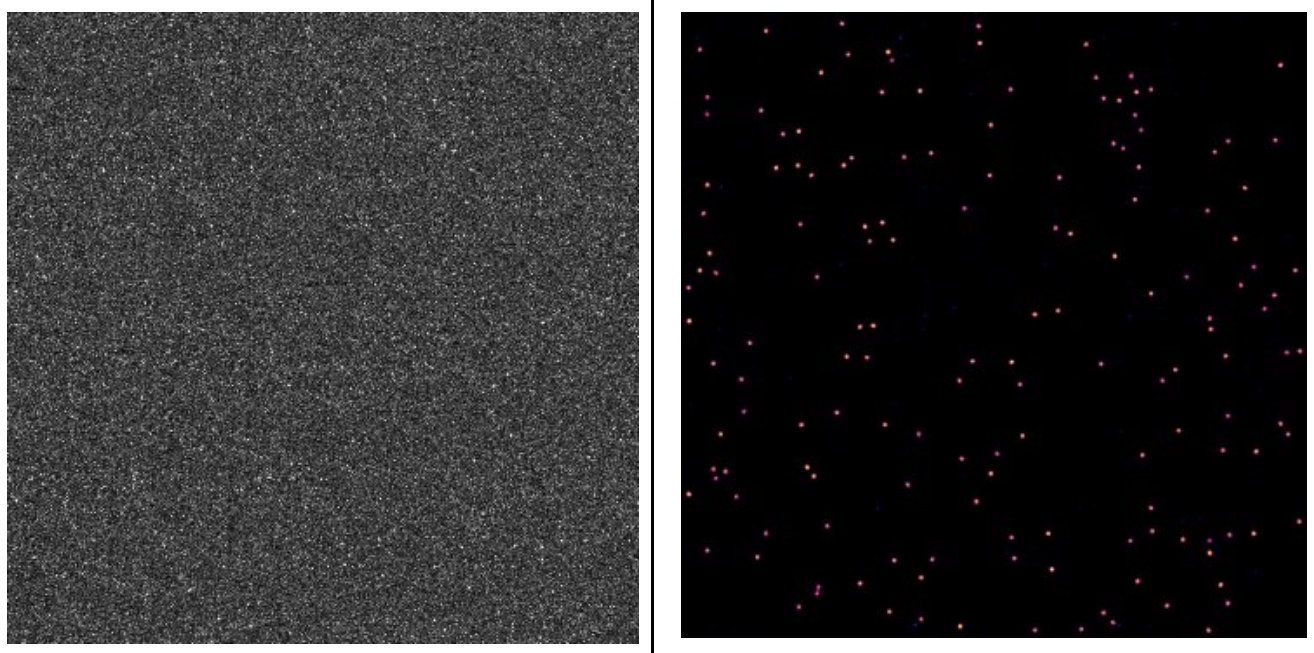

**Figure 8** fractal distribution of atoms before S-Dirac (left, input PSNR = 6.713 dB) and after (right, output PSNR=36.31 dB). Size: 1024x1024 $pixels^2$ , 1 pm/pixel

When much more noise is added, it becomes more and more difficult to extract the atoms from the noise, and the global evolution of SNR resulting from the digital reconstruction is represented in Figure 9.

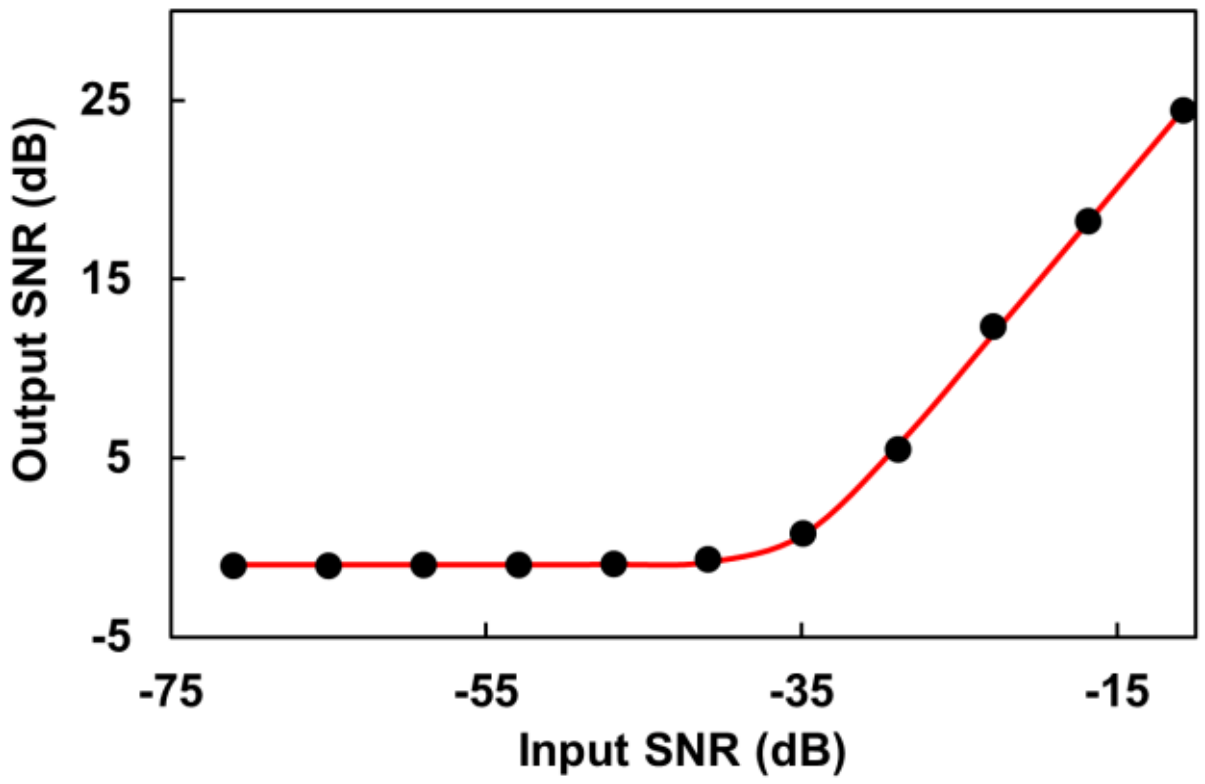

**Figure 9.** SNR before and after S-Dirac for a fractal distribution of atoms.

This curve is consistent with an empirical Hill model:

$$y= a+b \ln(1+\exp(c(x-d))) \quad (8)$$

with $a=-0.97$, $b=2.18$, $c=0.48$ and $d=-35.19$. In the region below $d$, false-positive atomic detections might occur after S-Dirac due to the overwhelming noise. Hence the reconstruction should be considered as fully reliable only above $d$. The SNR range is very broad, which demonstrates the significant denoising efficiency of the S-Dirac reconstruction. The accuracy of the reconstruction is quantified in Figure 10.

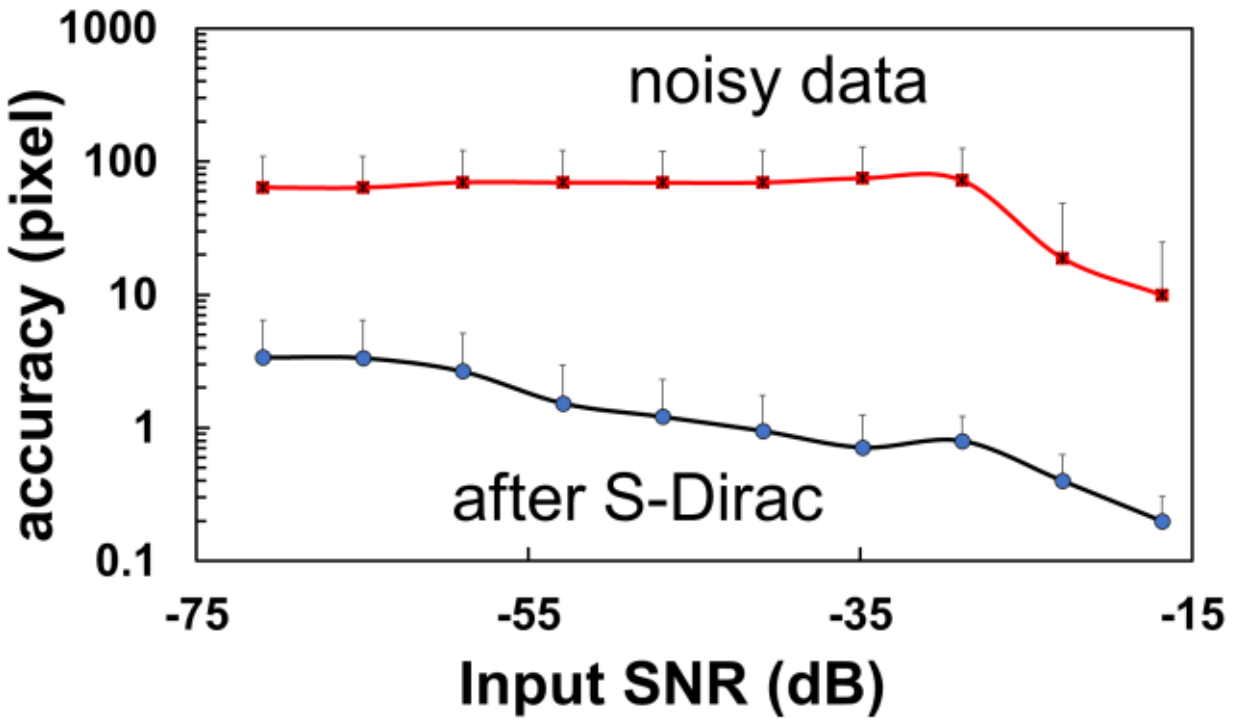

**Figure 10** Average accuracies versus input PSNR for a fractal distribution of atoms. The vertical error bars upwards represent the standard deviations of the distributions of accuracies. The smaller (hence better) accuracy is obtained after S-Dirac, for a broad range of noise levels.

The accuracy is strongly improved in all cases after S-Dirac reconstruction, which is very useful for atomistic interpretation, for instance in the case of strain mapping at the atomic scale.

The full distribution of accuracies is represented in Figure 11 in the case of fractal distributions of 156928 atoms. The distributions may be approximated by the asymmetric generalized normal distribution model of Equation (1).

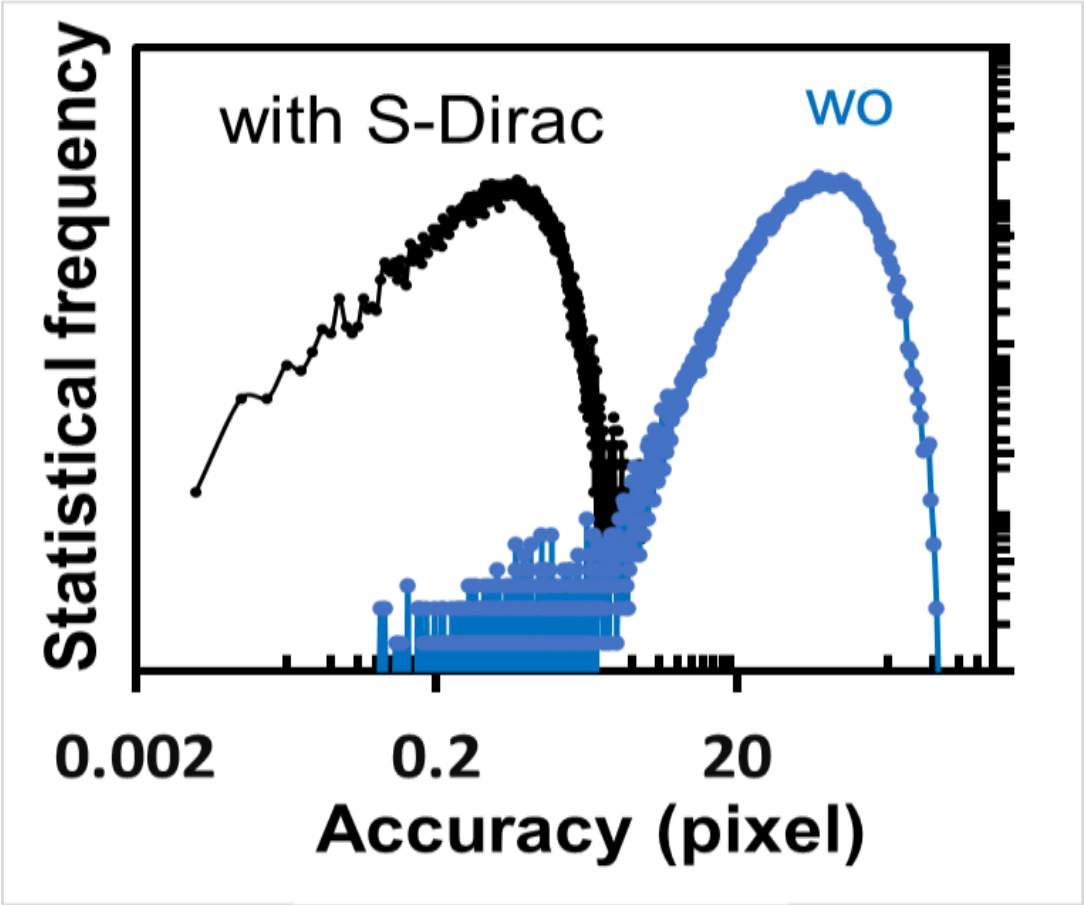

**Figure 11.** Accuracies after S-Dirac for fractal distributions of 156928 atoms in the case of an input PSNR of 0.702 ±0.002 dB .

From these statistical data, the effect of noise on accuracy is quantified, and the results are summarized in Table 1. These results demonstrate that the S-Dirac reconstruction strongly improves the SNR, the PSNR and the accuracies, even for huge levels of HRTEM noise added to the ground truth image .

| Before S-Dirac | | | After S-Dirac | | |
|---|---|---|---|---|---|
| SNR (dB) | PSNR (dB) | Accuracy (pixel) | SNR (dB) | PSNR (dB) | Accuracy (pixel) |
| -70.986 | -41.442 | 64.088 | -1.026 | 22.934 | 3.391 |
| -64.966 | -35.422 | 63.939 | -1.022 | 22.938 | 3.364 |
| -58.945 | -29.401 | 70.156 | -1.012 | 22.947 | 2.664 |
| -52.924 | -23.380 | 69.713 | -0.990 | 22.969 | 1.536 |
| -46.904 | -17.360 | 69.568 | -0.925 | 23.034 | 1.216 |
| -40.883 | -11.339 | 69.737 | -0.669 | 23.290 | 0.953 |
| -34.863 | -5.319 | 75.226 | 0.741 | 24.700 | 0.714 |
| -28.842 | 0.702 | 72.374 | 5.459 | 29.418 | 0.801 |
| -22.821 | 6.723 | 18.846 | 12.352 | 36.312 | 0.402 |
| -16.801 | 12.743 | 9.895 | 18.236 | 42.195 | 0.199 |
| -10.780 | 18.764 | 0.072 | 24.399 | 48.358 | 0.099 |

**Table 1** Quantification of SNR, PSNR and average accuracies for various levels of HRTEM noise added to fractal distributions of 156928 atoms.

The corresponding evolutions of RMSE and MAE are represented in Figure 12. These curves are consistent with the Richards model (9), classically used to estimate a logistic S-shaped curve.

$$y = \frac{a}{[1 + b \exp[c(x - d)]]^e} \quad (9)$$

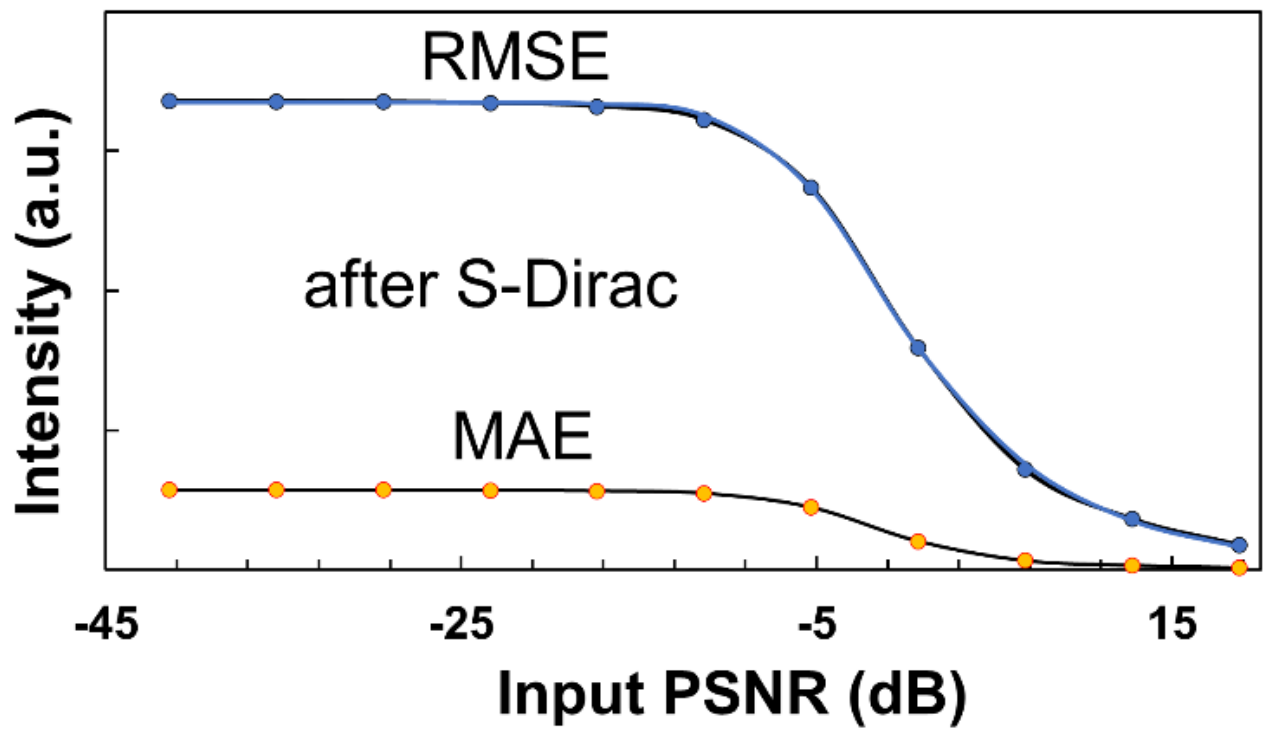

**Figure 12.** Evolution of RMSE and MAE after S-Dirac versus input PSNR for fractal distributions of 156928 atoms.

The best fits lead to a= 3347.52, b=0.11, c=0.37, d=-10.68, e=0.35 for RMSE and a= 571.39, b=0.11, c=0.42, d=-9.93, e=0.43 for MAE. Now to compare these results with literature, the experimental case of a silicon dislocation core is studied with the same methodology .

### *4.2) Experimental case of a silicon dislocation core*

To benchmark the denoising performance of S-Dirac reconstruction against state-of-the-art methods, we used the image of the Si [110] edge dislocation core published by C. Zhang et al. [67]. The ground truth image, its noisy variant, and the reconstructed image after S-Dirac are represented in Figure 13 from left to right. The statistics is averaged on 256 images, hence on 10752 spots.

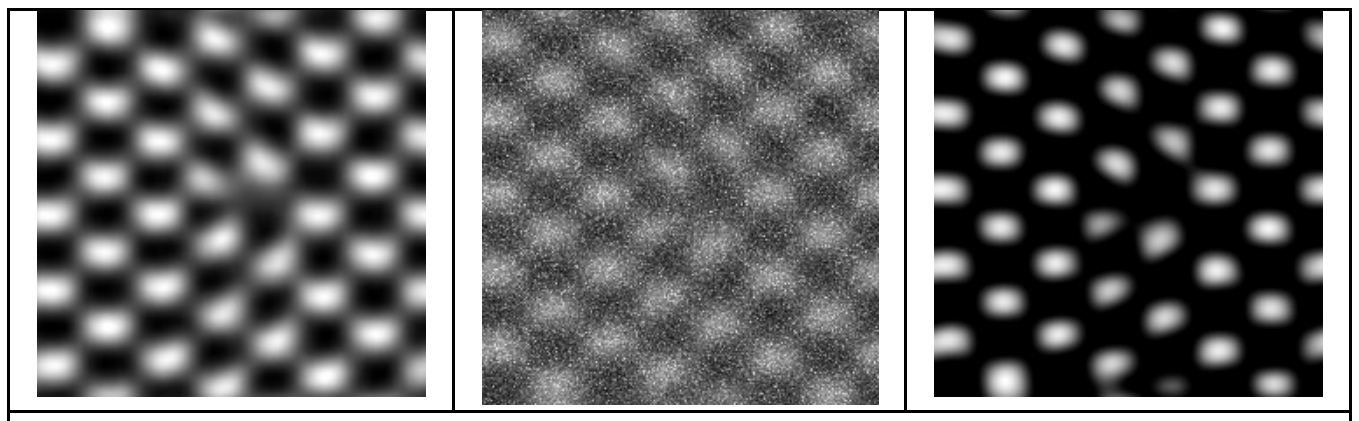

**Figure 13** Reference image of a Si [110] edge dislocation core (left), after noising (center, PSNR=0.692 dB) and after S-Dirac reconstruction (right, PSNR=32.599). size: 1024x1024 $pixels^2$ , 2224x2224 $pm^2$ .

The HRTEM experimental noise is used here again with chosen additive proportions, to cover a broad range of input PSNR. After the S-Dirac data treatment, the reconstructed image (right) consists in a sparse distribution of spots on a dark background, free from noise and distortions.

The denoising performance of the S-Dirac treatment is quantified in Figure 14. This curve is consistent with the empirical Hill of Equation 8 with a= 0.9, b=3.97, 0.26 and d=-37.3, for FAIR purposes.

The distribution of accuracies before and after S-Dirac are represented in Figure 15. A huge improvement is obtained, and this trend is obtained for all the cases tested so far, even the most complex ones.

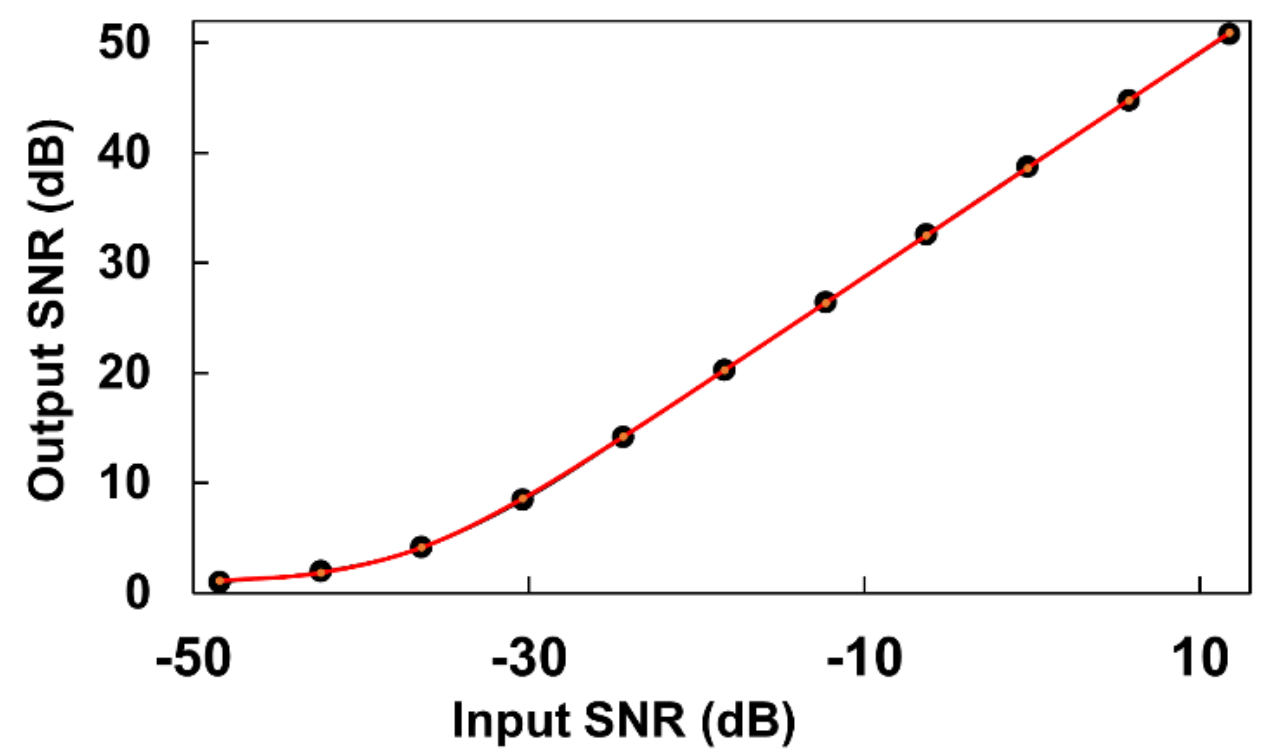

**Figure 14.** SNR after S-Dirac for the Si [110] edge dislocation core of Figure 12.

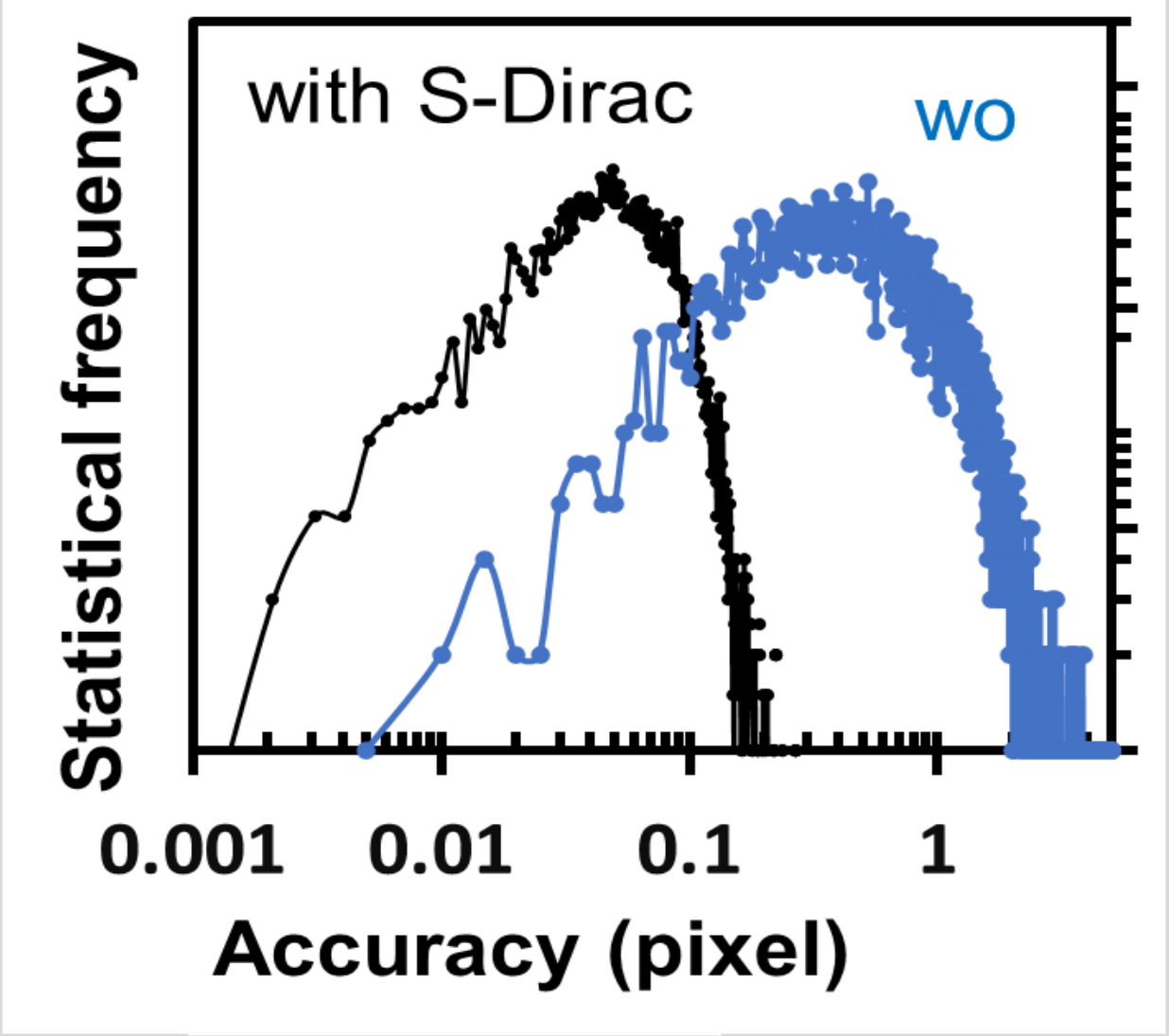

**Figure 15.** Distribution of accuracies before and after S-Dirac for a Si dislocation core in the case of an input PSNR of 0.692 ±0.002 dB

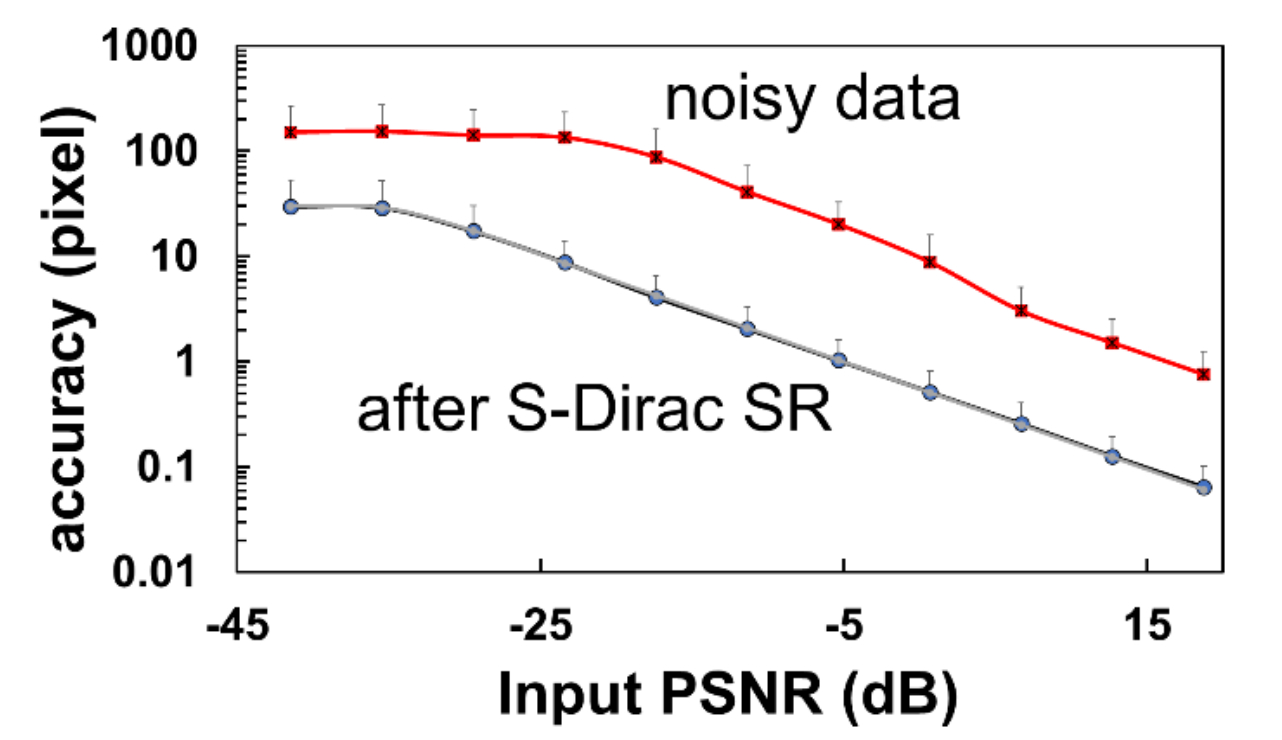

**Figure 16.** Average accuracies versus input PSNR after S-Dirac for a Si dislocation core. These curves are consistent with an empirical Richards model. The error bar represents the standard deviation of the distributions.

The gain in accuracy provided by the S-Dirac treatment for the Si dislocation case is quantified in Figure 16. These curves are consistent with an empirical Richards model (9) with a=30, b=0.1, c=0.9, d=-36.52, e=0.13 after S-Dirac reconstruction, for easy comparison with literature if required.

The improvements in SNR, PSNR and average accuracies in the case of the Si dislocation core are summarized in Table 2.

| Before S-Dirac | | | After S-Dirac | | |
| --- | --- | --- | --- | --- | --- |
| SNR (dB) | PSNR (dB) | Accuracy (pixel) | SNR (dB) | PSNR (dB) | Accuracy (pixel) |
| -48.422 | -41.452 | 151.149 | 1.024 | 11.346 | 29.942 |
| -42.401 | -35.432 | 153.542 | 1.975 | 12.298 | 29.005 |
| -36.381 | -29.411 | 140.815 | 4.163 | 14.486 | 17.364 |
| -30.360 | -23.390 | 134.485 | 8.447 | 18.770 | 8.745 |
| -24.339 | -17.370 | 87.972 | 14.192 | 24.514 | 4.095 |
| -18.319 | -11.349 | 40.916 | 20.301 | 30.624 | 2.055 |
| -12.298 | -5.329 | 20.170 | 26.432 | 36.755 | 1.029 |
| -6.278 | 0.692 | 8.811 | 32.599 | 42.922 | 0.514 |
| -0.257 | 6.713 | 3.024 | 38.756 | 49.078 | 0.257 |
| 5.763 | 12.733 | 1.506 | 44.776 | 55.099 | 0.127 |
| 11.783 | 18.754 | 0.754 | 50.790 | 61.113 | 0.064 |

**Table 2** Quantification of SNR, PSNR and average accuracies for various levels of experimental HRTEM noise added to the reference image of a Si [110] edge dislocation core [67].

From these results, it is clear that the S-Dirac data treatment produces a huge improvement in SNR, PSNR and accuracies during the atomistic analysis of high resolution TEM or STEM datacubes, in a broad range of signal over noise ratios. The evolution of RMSE and MAE versus input PSNR is presented in Figure 17 and once again the curves are consistent with an empirical Richards model using a=17186.85, b=0.17, c=0.21, d=-37.81, e=0.6 for RMSE and a=11405.31, b=0.65, c=0.18, d=-33.18, e=0.7 for MAE.

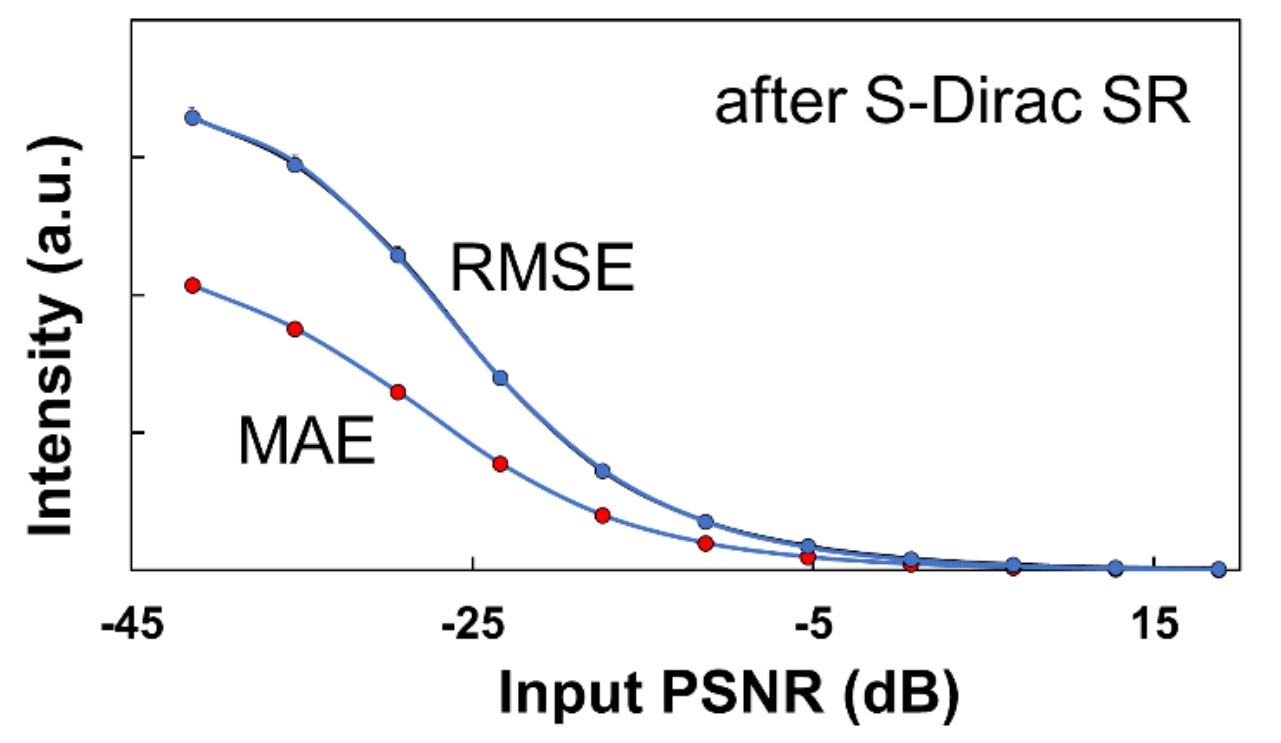

**Figure 17.** Evolution of RMSE and MAE after S-Dirac versus input PSNR for the reference image of the Si [110] edge dislocation core [67].

In summary, the S-Dirac reconstruction method is powerfull to perform an atomic decomposition of high resolution TEM or STEM datacubes, with significant denoising performance and increased accuracy. Furthermore, this paper establishes a general framework for quantifying the impact of noise on measurement accuracy during an atomic decomposition of a HRTEM or HRSTEM datacube.

### *4.3). Discussion: fields of application and perspectives*

The PSNR is a standard reference metric to estimate the corrupting effect of noise and to perform benchmarking. The comparison between the S-Dirac approach and the state of the art literature for this metric is represented in Figure 18.

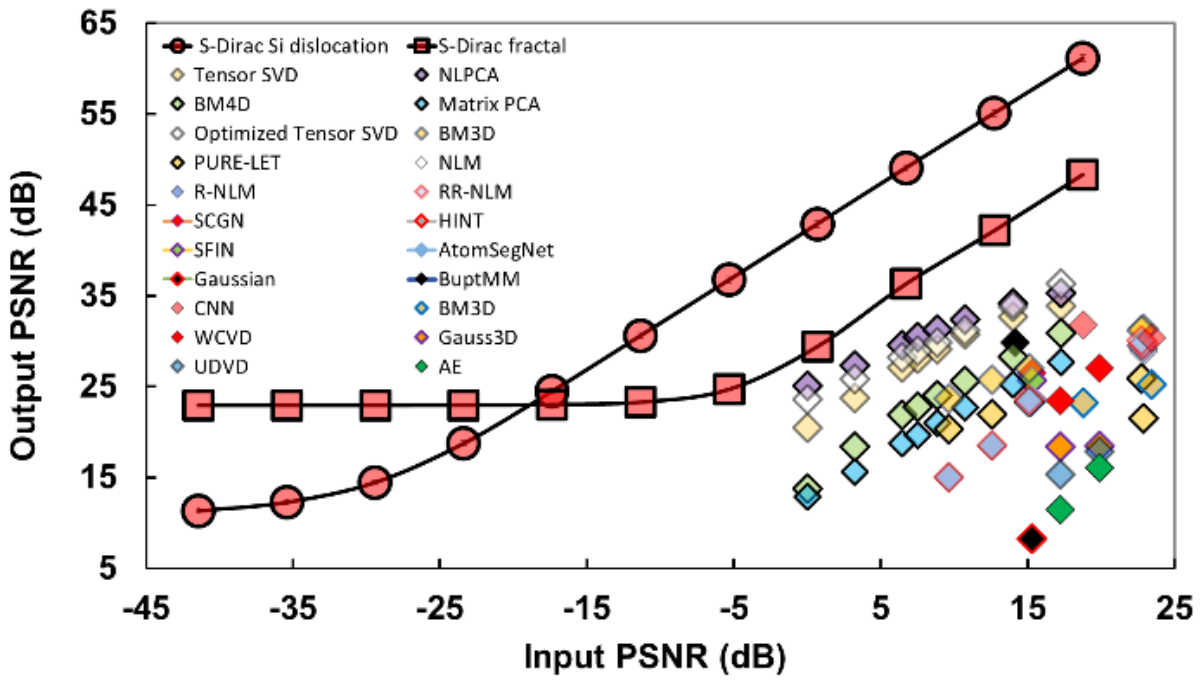

**Figure 18.** Output PSNR after S-Dirac reconstruction for the reference Si [110] edge dislocation core (circles) and for the fractal distribution of atoms (squares) compared to state of the art literature : tensor SVD [67], BM4D [68], PURE-LET [69], R-NLM [70], SCGN [71], SFIN [72], Gaussian, CNN [73], WCVD [74], UDVD [75], NLPCA [76], matrix PCA[77], BM3D [78], NLLM [79], RR-NLM [79], HINT [80],[81], AtomsegNet [82], BuptMM [83], BM3D [82], Gauss 3D [74], AE [84].

In terms of PSNR, the S-Dirac approach clearly outperforms all existing methods, even those based on sparse modeling such as SVD based [67]. Concerning the average accuracies, the values reported by Han et al. [85] for an input PSNR of 22.2 (measured from his fig.5) are 0.71 (STD 0.51) for PRESTem, 1.88 (STD 1.17) for PPA, 1.82 ( STD 1.54) for CalAtom and 0.83 (STD 0.35) for Atomap, whereas our method provides an estimated accuracy of 0.04 pixel (STD 0.027). Hence the S-Dirac method also clearly outperform all of these methods in terms of accuracy.

From these data, it is now possible to estimate the expected accuracy after measuring the input PSNR of an experimental datacube and performing the corresponding simulations with and without noise. With proper pixel calibration, a realistic picoscopy should now be feasible using the S-Dirac reconstruction method applied to high resolution TEM data, if the input PSNR is sufficiently low.

The S-Dirac SR method is universal by design hence ideal for precise atomic-scale modeling of the structure, the chemistry, and the reactions of all interfaces and materials including 2D [50] or interstitials [51], or other complex defects like defects in graphene [52]. By converging towards ideality in 4 hyperspaces and time, the method numerically increases the accuracy, taking advantage of the intrinsic physical sparsity of atoms in materials. The S-Dirac SR process is an atomic decomposition [86] in real space, mathematical and physical, to isolate the real atomic positions from the experimental distortions and the associated noise, with a level of sparsisty controlled by the size of the HBSG kernell. Compared to AI-based models, no hallucination is possible with this fully deterministic approach. The advantage of the direct convolutional approach is the deterministic universality, speed and frugality, as opposed to expensive and learning-dependent AI-based methods.

## 5. Conclusions

In summary, the S-Dirac super-resolution is a useful numerical tool to perform an accurate atomic decomposition of HR(S)TEM datacubes. The extreme noise removal completed by distortion corrections lead to the reconstruction of images into a sum of S-Dirac spikes precisely located at the most probable atomic locations, which greatly enhances image resolution and precision compared to traditional purely instrumental techniques. The S-Dirac tool is fast and valid for all materials, interfaces and all type of measurable defects tested so far. Combined with aberration- corrected microscopes, it has the potential to tackle hard problems such as the chemically-selective atomistic modeling and other multidisciplinary challenges imposed by the semiconductor industry.

## 6. Acknowledgements

I thank LETI for funding this work and the scientific reviewers for their critical analysis of the method and manuscript, the many microscopists who published the images that enabled the development of this method, and lastly the literature in the field of denoising and super-resolution that inspired this work.

## 7. Author Declarations

The author declares his commitment to the highest standards of inclusion and ethics. The data that support the findings of this study are available within the article and from the corresponding author upon reasonable request.

## 8. Conflict of interest

The methodology is patented.

## 9. Data & code availability

All data are included in the paper. The codes are available upon licencing.